%% file: main.tex
\documentclass[11pt]{article}

\usepackage{mystyle}
\usepackage{contributors}
\usepackage{mymath}

\title{Memory as the Price of Reduction: \\ Correlations in Stochastic Models of the Geodynamo}

\date{\today}

\begin{document}
\maketitle

\begin{abstract}
\input{sections/abstract}
\end{abstract}

\section{Introduction}
\label{sec:introduction}
\input{sections/introduction}

\section{Methods}
\label{sec:methods}
\input{sections/methods}

\section{Results}
\input{sections/results}

\section{Discussion}
\input{sections/discussion}

\section{Conclusions}
\label{sec:conclusions}
\input{sections/conclusions}

\section*{Acknowledgments}
\input{sections/acknowledgements}

\section*{Author contributions}
\input{sections/contribution}

\section*{Data availability}
\input{sections/software}

\section*{Competing interests}
The authors declare no competing interests.

\appendix

\section{Simulation setup}
\label{appendix:simulations}
\input{appendices/A1}

\section{Asymmetry around a reversal}
\label{appendix:asymmetry-definitions}
\input{appendices/A2}

\section{Symmetric double-well diffusion cannot reproduce the time-asymmetry of geomagnetic reversals}
\label{appendix:symmetric-diffusion}
\input{appendices/A3}

\printbibliography[heading=bibintoc, title={References}]

\end{document}

%% file: sections/abstract.tex
 Reduced-order models based on stochastic differential equations (SDEs) are widely used to describe the long-term variability of the axial dipole, including geomagnetic reversals. These models are typically driven by white noise, or by noise with correlation times of at most about one kiloyear, a choice often motivated by the convective overturn time of the outer core. Here we show that such short memory is incompatible with the paleomagnetic record. We introduce three tests, each based on a different statistic and compared against a different dataset: (i) the clustering of consecutive chrons in the geomagnetic polarity timescale; (ii) the time asymmetry of the paleointensity around reversals, characterized by a slow decline followed by a fast recovery, observed in the Sint-2000 and PADM2M reconstructions; and (iii) the ordinal pattern statistics of relative paleointensity records from marine sediments. All three tests reject memoryless or weakly correlated forcing, and together require a noise correlation time of at least ${\sim}4\,\mathrm{kyr}$, with values of ${\sim}10\,\mathrm{kyr}$ most consistent with observations, an order of magnitude longer than those currently in use. We argue that this long memory is the natural outcome of reducing the high-dimensional dynamics of the outer core to a few variables, as formalized by the Mori--Zwanzig framework. Beyond SDEs, the three tests provide a diagnostic of whether any description of the axial dipole, stochastic or deterministic, is consistent with the paleomagnetic record at millennial timescales.

%% file: sections/introduction.tex
Fluctuations of the geodynamo occur at a broad range of timescales, ranging from short-term variations to long-term changes \citep{Courtillot_Mouel_1988, Sadhasivan_Constable_2022}.
Among the latter, reversals of the dominant component of Earth's magnetic field, the axial dipole (AD), are among the most fascinating yet challenging physical processes in geophysics.
During a reversal, the intensity of the magnetic field weakens as a prelude to a change in the direction of the AD.
Although first described by French geologist Bernard Brunhes in 1906 \citep{brunhes1906recherches, mitchell2018spinning}, the causes behind geomagnetic reversals are still unknown and highly debated within scientific circles. 
Nevertheless, the mechanisms driving reversals offer key insight into the physics of Earth's dynamo and planetary behavior \citep{aubert_observations_2010,wicht_theory_2010}, while reversals themselves may have important consequences for Earth's biosphere \citep{Channell_Vigliotti_2019, Pan_Li_2023} and for modern technological infrastructure and satellite systems \citep{mukhopadhyay_wandering_2025}.

The physics of geomagnetic reversals has long been studied in geophysics through theoretical \citep{parker_occasional_1969}, computational \citep{Glatzmaiers_Roberts_1995}, and even laboratory approaches \citep{Gailitis_1999}. 
Modeling the geodynamo, that is, the process by which Earth's conducting liquid outer core generates a sustained magnetic field, requires solving complex magnetohydrodynamic partial differential equations, and can be computationally very demanding \citep{Dormy_2025, Schaeffer_Jault_Nataf_Fournier_2017}.
This limitation motivates the development of reduced-order models that, although simpler and easier to simulate, still capture some of the key properties of reversals.
These models fall into two families: those based on low-dimensional chaos and those based on scalar stochastic differential equations (SDEs) \citep{Gwirtz_Morzfeld_Fournier_Hulot_2020}. 
In this work, we focus our attention on SDE-based modeling, as these models are widely used in the literature \citep[e.g.,][]{Meduri_Wicht_2016,Buffett_Davis_2018, Morzfeld_Buffett_2019, Gwirtz_Morzfeld_Fournier_Hulot_2020, Gwirtz_Davis_Morzfeld_Constable_Fournier_Hulot_2022, Sadhasivan_Constable_2022}. 
SDE-based models rely on the well-understood theory of meta-stable states to explain the transition between states of normal and reverse polarity, typically under the effect of a double-well effective potential and stochastic noise \citep{Hänggi_Talkner_Borkovec_1990}.
Models based on SDEs include P09 \citep{Petrelis_Fauve_Dormy_Valet_2009}, the double-well (DW) potential model \citep{Morzfeld_Buffett_2019}, and the SDE-based model with autocorrelated noise (DB21) \citep{Davis_Buffett_2021}.
Other recent models proposed in the literature within the scope of stochastic modeling include models based on tipping point theory \citep{Alberti_Florindo_Michelis_Consolini_2023}, and coupled systems of SDEs \citep{Molina-Cardín_Dinis_Osete_2021}.

In this Letter, we argue that the noise driving SDE models of the geodynamo must have a correlation time of at least ${\sim}4\,\mathrm{kyr}$, and most consistently in the range $6\text{--}20\,\mathrm{kyr}$, in order to account for a range of paleomagnetic observations.
This is an order of magnitude longer than the $0.5\,\mathrm{kyr}$ adopted by \citet{Davis_Buffett_2021}, and longer still than the correlation times built into other colored-noise models of the dipole.
The need for long-range correlations in such models has been suggested before \citep{Carbone_Sorriso-Valvo_Vecchio_Lepreti_Veltri_Harabaglia_Guerra_2005}, yet uncorrelated noise remains in common use \citep[e.g.,][]{Buffett_2024, Buffett_Avery_2025}.
Correlated noise has been introduced to reproduce the observed power spectrum, first by \citet{Buffett_Matsui_2015} and later by \citet{Sadhasivan_Constable_2022}.
However, the correlation times adopted in these models are too short to account for important features imprinted in the paleomagnetic record.

We reach this conclusion by examining three distinct properties of the dipole fluctuations, namely the clustering of consecutive chrons, the asymmetry of the paleointensity around a reversal, and the fluctuations of the paleointensity characterized by the statistics of ordinal patterns, each compared against a different paleomagnetic dataset using an independent hypothesis test.
These three distinct properties can be used to evaluate the capacity of any numerical model aiming to realistically reproduce the observations in the paleomagnetic record in millennial timescales. 
Rather than being an ad hoc addition, such long-range correlations arise naturally when unresolved degrees of freedom involved in the dynamics of the Earth’s liquid core are removed in a reduced-order description.
Accounting for them brings SDE models of the geodynamo into closer agreement with the paleomagnetic record.

%% file: sections/methods.tex
The time evolution of the axial dipole moment $X_t$ can be modeled as a stochastic process described by the SDE
\begin{equation}
    dX_t = v(X_t, t) dt + g(X_t) \eta_t dt,
    \label{eq:SDE_original}
\end{equation}
where $v(X_t, t)$ is the drift term and $g(X_t) \eta_t$ is the stochastic forcing \citep{Davis_Buffett_2021}.
In general, we are going to assume that the noise term does not depend on $X_t$ and $g \equiv 1$, but this is not required.
The noise process $\eta_t$ is a Gaussian process (i.e., for every finite set of times $t_1, t_2, \ldots, t_d$, the vector $(\eta_{t_1}, \eta_{t_2}, \ldots, \eta_{t_d})$ follows a multivariate normal distribution) with mean and covariance functions given by 
\begin{equation}
    \mathbb{E}[\eta_t] = 0, \qquad \mathbb{E}[\eta_t \eta_s] = \sigma^2 \exp \left( -\frac{|t - s|}{\theta} \right),
\end{equation}
with $\sigma$ and $\theta$ the noise level and correlation time, respectively.
This choice of correlation is very flexible and convenient for modeling, although it can be limiting when modeling multiscales processes (see Conclusion).
Notice that for $\theta > 0$ the process $X_t$ is non-Markovian, with larger values of $\theta$ corresponding to longer memory.
In particular, the Gaussian process $\eta_t$ producing colored noise can be constructed as the solution of an Ornstein--Uhlenbeck process, that is, as the trajectories of the SDE
\begin{equation}
    d\eta_t = - \frac{1}{\theta}\eta_t dt + \sqrt{\frac{2\sigma^2}{\theta}} dW_t,
    \label{eq:OU}
\end{equation}
where $W_t$ is the standard Wiener process \citep{hanggi1984bistable}.
The case of white noise driving $X_t$ can be recovered in the zero-$\theta$ limit $\sigma^2 = 1/(2\theta)$ and $\theta \rightarrow 0$ \citep{pavliotis2014stochastic}, where \eqref{eq:SDE_original} simply becomes
\begin{equation}
    dX_t = v(X_t, t) dt + g(X_t) \circ dW_t.
    \label{eq:SDE_white}
\end{equation}
Most of the models used in the literature can be specified by a choice of drift and noise term. 
In particular, in this work we will consider the same double-well potential used in \citet{Davis_Buffett_2021}.
This is characterized by a drift term $v(x) = - \gamma (x / x_0) (|x| - x_0)$ with two stable equilibria at $\pm x_0$, with $x_0 = 5.23 \times 10^{22}\,\mathrm{A\,m^2}$.
In \citet{Davis_Buffett_2021} the authors considered correlated noise with correlation time $\theta_0 = 0.5\,\mathrm{kyr}$.
The choice of this drift term is driven by two main factors. 
First, it induces a symmetric double-well potential that phenomenologically describes the two meta-stable states of normal and reverse polarity. 
Second, as we will see later, the choice of drift term is not critical when evaluating some of the properties of the SDE trajectory induced by the aleatoric term.

%% file: sections/results.tex
In the following subsections, we run three independent yet complementary tests that characterize the nature of the stochastic forcing in the SDE models.
In all cases, the null hypothesis corresponds to explaining the observations with an SDE model driven by noise with parameters $\theta$ and $\sigma$.
Although rejection of the null hypothesis for the case of white noise ($\theta = 0$, Equation \eqref{eq:SDE_white}) provides statistical evidence against white noise, we will see that the same tests pass for cases with correlated noise for a large enough value of $\theta$.
A summary of each one of the tests and main results can be found in Figure~\ref{fig:illustration}.
Details about the simulation can be found in Appendix~\ref{appendix:simulations}.

\begin{figure}[t!]
    \centering
    \includegraphics[width=1.0\textwidth]{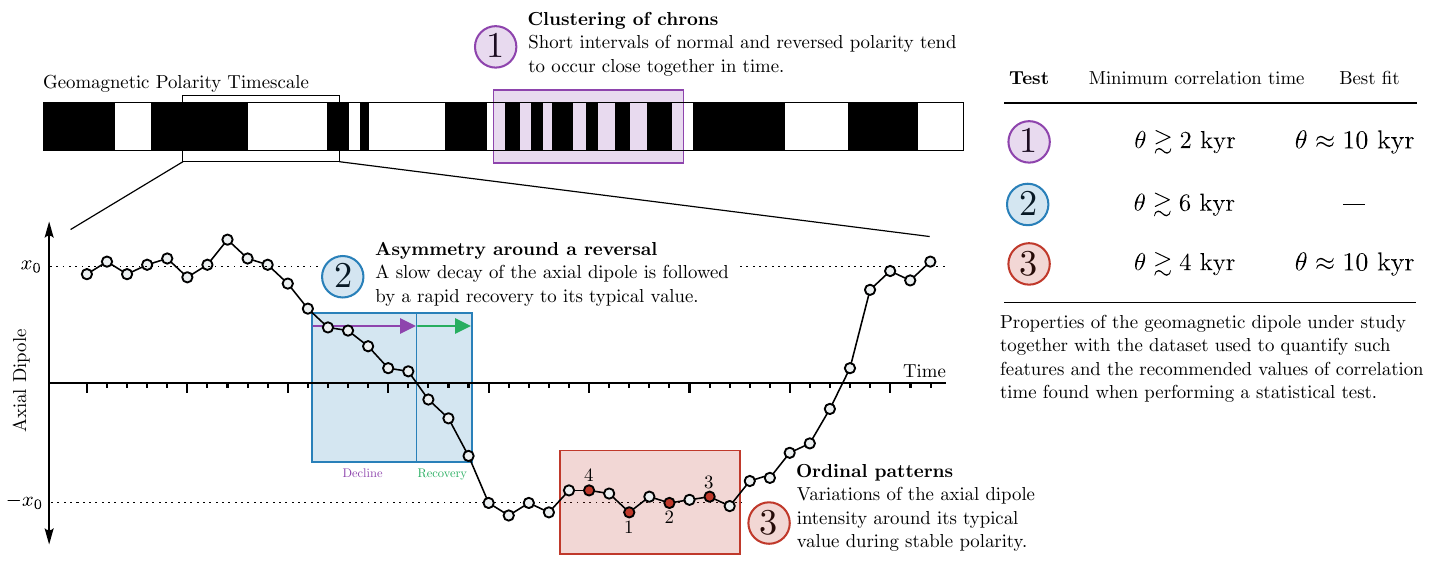} 
    \caption{Illustration of the three features in the paleomagnetic record characterized in this work.}
    \label{fig:illustration}
\end{figure}

\subsection{Test No1: Clustering of chrons}
\label{sec:test1}

Understanding whether the sequence of geomagnetic reversals follows an underlying pattern has been an open question in the geophysics community since the introduction of the first geomagnetic polarity timescale by \citet{Cox_Doell_Dalrymple_1964}.
Chrons of normal and reverse polarity do not follow a regular pattern, nor can they be fully described by the simple memoryless Poisson process originally proposed by \citet{Cox_1968}.
As \citet{Sadhasivan_Constable_2022} point out, such a process is too simple even when time-varying reversal rates are allowed.
Instead, reversals have been shown to exhibit a \textit{clustering} behavior in the length of consecutive polarity intervals: short chrons tend to occur together, and likewise for long chrons \citep{Carbone_Sorriso-Valvo_Vecchio_Lepreti_Veltri_Harabaglia_Guerra_2005}.

To test this clustering behavior against a null hypothesis of an uncorrelated, memoryless process, we turn to the class of SDEs that naturally generate approximately Poissonian transition statistics: for a symmetric bistable system, the intervals between consecutive transitions from one stable state to the other are approximately exponentially distributed, once short excursions that fail to reach the opposite state are filtered out.
Characterization of the level crossings and escape times of SDEs has been extensively studied in the literature \citep[e.g.,][]{Hänggi_Talkner_Borkovec_1990, Gardiner2009}.
Assuming we start from a normal polarity state, we define the crossing of the process $X_t$ between states of normal and reverse polarity as
\begin{equation}
    T_{i}^- = \inf \{ t > T_{i-1}^+ : X_t < -h_0 \},
    \qquad
    T_{i}^+ = \inf \{ t > T_{i}^- : h_0 < X_t \}
\end{equation}
for $i = 1, 2, \ldots$, and $T_0^+ = 0$ the initial time of the simulation.
Here $h_0 > 0$ is some threshold parameter smaller than the equilibrium value of the process.
For simplicity, we selected $h_0 = x_0 / 2$.
Under this definition, chrons of normal (reverse) polarity start at each $T_i^+$ ($T_i^-$).
Chrons are then delimited by the separation times $T_i$ defined as $T_{2i} = T_i^+$ and $T_{2i-1} = T_i^-$.
A strictly positive threshold $h_0$ is required because, for an SDE whose diffusion coefficient does not vanish at a given level $a$ ($g(a) \neq 0$), the process, upon first reaching $a$, returns to it infinitely many times in any arbitrarily short subsequent time interval (see Theorem 2.28 in \citet{MortersPeres2010}).
This means we cannot simply define the beginning/end of a chron with the condition $X_t = 0$. 
Interestingly, this filtering is not only a technical necessity for handling SDEs, but also mirrors a real issue in how chrons are defined observationally given the presence of small \textit{wiggles} around the time of a reversal \citep{Cande_Kent_1992, cande1995revised}.
In practice this is not a strong limitation, since chrons are defined to be longer than $30\,\mathrm{kyr}$---well above the scale being filtered out here \citep{Cande_Kent_1992}.
Below that threshold, cryptochrons and excursions can further complicate the characterization of chrons \citep{Ogg_2012}.
For a symmetric bistable SDE such as the one considered here with $\theta = 0$, the lags between consecutive crossing times $T_{i+1} - T_i$ are independent and exponentially distributed in the weak-noise limit for large enough $h_0$, that is, the crossings form a Poisson process \citep{Day01011983, berglund2011kramers}.
Importantly for our analysis, this is no longer true in the case of colored noise \citep{Bray_McKane_1989}.

In this work, we implement a goodness-of-fit hypothesis test based on the work of \citet{Carbone_Sorriso-Valvo_Vecchio_Lepreti_Veltri_Harabaglia_Guerra_2005}, which introduces the statistic
\begin{equation}
    H_i = \frac{2\delta t_i}{2\delta t_i + \delta\tau_i},
\end{equation}
where $\delta t_i = \min\{ T_{i+1} - T_i, T_i - T_{i-1}\}$ and $\delta\tau_i$ is the length of the chron adjacent to whichever side of $\delta t_i$ was shorter, that is, $\delta\tau_i = T_{i+2} - T_{i+1}$ (if $\delta t_i = T_{i+1} - T_i$) or $\delta\tau_i = T_{i-1} - T_{i-2}$ (if instead $\delta t_i = T_{i} - T_{i-1}$).
Under the null hypothesis of an uncorrelated SDE driving the dynamics of the axial dipole moment and in the weak-noise limit, we have $H_i \sim \text{Unif}[0,1]$ (although these are not independent of each other) \citep{bi1989correlations}.
Notice that this null holds regardless of the drift term, meaning that the distribution of $H_i$ is approximately uniform for uncorrelated noise no matter how the drift is designed, so this test isolates the structure of the noise term specifically.
For SDEs with noise characterized by the correlation time $\theta$, we test the null $H_0: H_i \sim F_\theta$, with $F_\theta$ the marginal distribution of $H_i$ generated by the SDE.
Notice that $F_\theta$ is no longer the uniform distribution, but it can be estimated at any desired level of precision by sampling from multiple realizations of the SDE.
We implement the Anderson--Darling test for the null hypothesis $F_\theta(H_i) \sim \text{Unif}[0,1]$ \citep{Stephens_1974, lehmann2005testing}, which rejects when the discrepancy statistic $A^2$ between the two distributions is sufficiently large.

\begin{figure}[t!]
    \centering
    \includegraphics[width=1.0\textwidth]{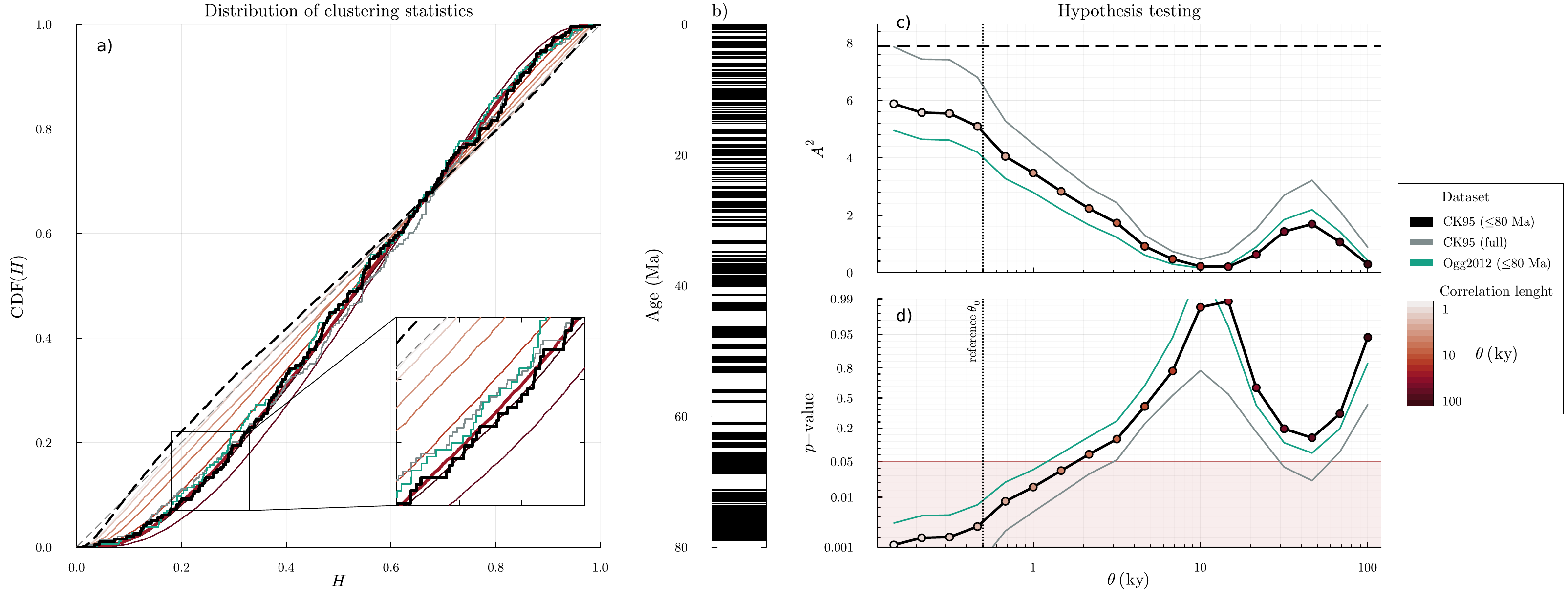} 
    \caption{Clustering statistic $H$ across a range of correlation times $\theta$, compared against the CK95 geomagnetic polarity timescale. 
    \textbf{a)} Empirical CDF of $H$ for the data (black) and for simulations at each $\theta$ (colored by $\theta$, see colorbar). The figure also includes the distribution of the full dataset up to $\approx 157\,\mathrm{Ma}$ (gray) and the updated dataset from \citet{Ogg_2012} (green).
    \textbf{b)} Distribution of normal and reverse polarities for the last $80\,\mathrm{Ma}$ according to \citet{cande1995revised}. 
    \textbf{c)} Anderson--Darling statistic $A^2$ as a function of $\theta$. Lower values represent better fits.
    \textbf{d)} $p$-value as a function of $\theta$ for each dataset. The shaded area marks the rejection region.}
    \label{fig:chrons_clustering}
\end{figure}

Figure~\ref{fig:chrons_clustering}a shows the cumulative distribution function (CDF) of the statistic $H$ for different values of $\theta$.
Our target here is the empirical distribution of the values of $H_i$ calculated from the CK95 geomagnetic polarity timescale (Figure~\ref{fig:chrons_clustering}b) \citep{Carbone_Sorriso-Valvo_Vecchio_Lepreti_Veltri_Harabaglia_Guerra_2005}, starting from the end of the Cretaceous Normal Superchron ($\approx 80\,\mathrm{Ma}$).
We observe that small values of $\theta$ produce an almost uniform distribution, while larger values of $\theta$ better approximate the distribution of the observed chrons.
The Anderson--Darling statistic $A^2$ reveals a good fit between the SDE model and observations for $\theta \approx 10\,\mathrm{kyr}$ (Figure~\ref{fig:chrons_clustering}c).
A formal hypothesis test (Figure~\ref{fig:chrons_clustering}d) reveals a rejection region for $\theta \lesssim 2\,\mathrm{kyr}$ (a conservative threshold considering the small number of reversals).
To test the robustness of our results, we also considered the test when using all the CK95 polarity timescale up to $\approx 157\,\mathrm{Ma}$ (gray line) and the updated polarity timescale from \citet{Ogg_2012} (green line).
Both cases show minimal differences with the original results. 

\subsection{Test No2: Asymmetry around a reversal}

\begin{figure}[t!]
    \centering
    \includegraphics[width=1.0\textwidth]{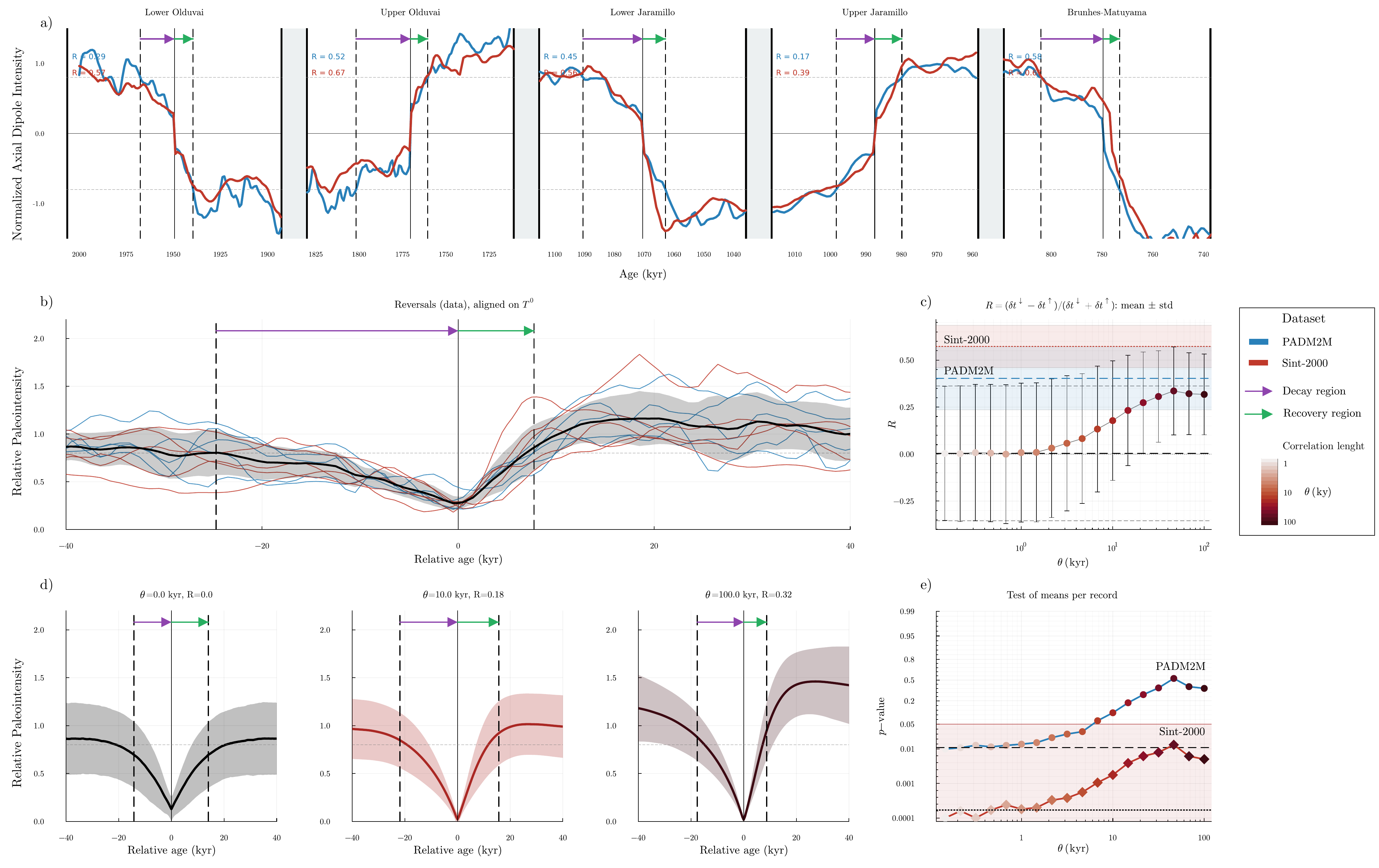}
    \caption{Asymmetry around reversals for a range of correlation times $\theta$, compared against the Sint-2000 and PADM2M reconstructions.
    \textbf{a)} Absolute paleointensity around the five reversals of the last $2\,\mathrm{Ma}$ in Sint-2000 (red) and PADM2M (blue). The vertical dashed lines together with the purple and green lines represent the decline and recovery intervals, respectively. Both reconstructions are normalized by their mean absolute dipole moment over $0\text{--}2\,\mathrm{Ma}$.
    \textbf{b)} Mean and standard deviation of all reversals shown in a) with the mean decline and recovery intervals. 
    \textbf{c)} Mean and standard deviation of $R$ (Equation~\eqref{eq:R_statistic}) for the simulations as a function of $\theta$ (dots, colored by $\theta$), with $\theta = 0$ shown as a black dashed line at zero. The horizontal lines and bands show the mean and standard deviation of $R_i$ over the five observed reversals for PADM2M (blue) and Sint-2000 (red).
    \textbf{d)} Simulated trajectories from the SDE model for different values of $\theta$, showing how increasing $\theta$ implies further asymmetry between the left and the right sides of a reversal.
    \textbf{e)} $p$-value of the test of means for each reconstruction as a function of $\theta$.}
    \label{fig:asymmetry}
\end{figure}

Paleointensities before and after reversals often show a slow decline followed by a rapid rise to the nominal value, forming a \textit{saw-toothed} shape in the paleointensity record \citep{Valet_2003}.
For example, \citet{Buffett_Avery_Davis_2022} reported an average decline time of ${\sim}45\,\mathrm{kyr}$ and an average recovery time of ${\sim}31\,\mathrm{kyr}$.
This phenomenon was observed in \citet{Valet_Meynadier_1993}, and since then different explanations have been proposed for this apparent asymmetry \citep[e.g.,][]{Kok_Tauxe_1996, Molina-Cardín_Dinis_Osete_2021, Buffett_Avery_Davis_2022, Buffett_2023}.
Figure~\ref{fig:asymmetry}a shows this asymmetry using the Sint-2000 (red) \citep{Valet_Meynadier_Guyodo_2005} and PADM2M (blue) \citep{Ziegler_Constable_Johnson_Tauxe_2011} reconstructions for the last $2\,\mathrm{Ma}$ around the five reversal events (we omit the Cobb Mountain subchron).
Furthermore, Figure~\ref{fig:asymmetry}b shows the average among the AD around a reversal.
In this section, we show that an SDE-based model with small or null autocorrelation cannot reproduce this behavior of the geomagnetic field.

We quantify the degree of asymmetry around an event by comparing how long the AD intensity takes to decline before a reversal with how long it takes to rebuild afterwards.
We define the decline and recovery intervals, $\delta t_i^\downarrow$ and $\delta t_i^\uparrow $, as the time elapsed since the field last had intensity $h$ before a reversal, and the time after a reversal until the field reaches that intensity again, respectively (see Appendix~\ref{appendix:asymmetry-definitions} for formal definitions).
We take $h = 0.8\,x_0$.
We then define the metric
\begin{equation}
    R_i = \frac{\delta t_i^\downarrow - \delta t_i^\uparrow}{\delta t_i^\downarrow + \delta t_i^\uparrow}.
    \label{eq:R_statistic}
\end{equation}
Since $R_i \in [-1, 1]$, values near zero indicate symmetry in the trajectory, while deviations towards $+1$ ($-1$) indicate a fast recovery (fast decline) of the paleointensity.

For a process with no memory ($\theta = 0$), it can be mathematically proven that the paleointensity around a reversal is symmetric in time, for any symmetric double-well potential and any even $g(\cdot)$.
The statement holds for the full distribution of reversal paths, so that $\mathbb{E}[R_i] = 0$ exactly under the null for the statistic $R_i$ defined above.
Although counterintuitive at first glance, this follows from the reversibility of one-dimensional diffusions combined with the symmetry of the potential, which together map the transition ensemble onto its own time reversal (see Appendix~\ref{appendix:symmetric-diffusion} for a formal statement); correlated noise escapes the argument precisely because it breaks reversibility.
This is our theoretical basis to argue that any SDE-based model aiming to reproduce the asymmetry around a reversal should include autocorrelation. 

Figure~\ref{fig:asymmetry}c shows the mean and standard deviation of the $R$ statistic for the SDE model at each value of $\theta$, computed over ${\sim}5000$ simulated transitions per value of $\theta$ (dots with error bars).
As expected, $R$ is consistent with zero for $\theta = 0$ ($R = 0.00 \pm 0.36$) and remains so for $\theta \lesssim 1\,\mathrm{kyr}$.
The red and blue horizontal lines and shaded bands show the mean and standard deviation of $R_i$ over the five observed reversals (Figure~\ref{fig:asymmetry}a) for Sint-2000 ($R = 0.57 \pm 0.11$) and PADM2M ($R = 0.40 \pm 0.17$), respectively.
This asymmetry is also evident in the mean and standard deviation of the trajectories generated by the SDE for increasing values of $\theta$ (Figure~\ref{fig:asymmetry}d).

To assess which values of $\theta$ are compatible with the observations, we perform a test of means for each reconstruction separately, since both records sample the same five reversals and are therefore not independent.
Under the null hypothesis, the five observed $R_i$ are draws from the distribution of $R$ generated by the SDE at a given $\theta$.
The test statistic is their sample mean, whose null distribution is obtained by resampling five simulated transitions.
For PADM2M the test rejects at level $\alpha = 0.05$ for $\theta \lesssim 5\,\mathrm{kyr}$ (Figure~\ref{fig:asymmetry}e).
For Sint-2000 the test rejects for all values of $\theta$.
This mismatch partly reflects differences in how the reconstructions and the simulations resolve the transition, in particular the different regression methods used to generate each dataset. 
In either case, the test rejects memoryless or weakly correlated noise for both reconstructions.
The fact that such a large correlation is required to reproduce the observed asymmetry may reflect a missing ingredient in the modelling of how sediments acquire their remanent magnetization, and may require further study.

\subsection{Test No3: Ordinal patterns}

Ordinal pattern statistics are a powerful tool to characterize the nature of a time series originating from a physical process.
Given an embedding dimension $d$ and embedding delay $\tau$, the ordinal pattern associated with the vector $Z_t^{d, \tau} = (X_t, X_{t+\tau}, \ldots, X_{\tau+(d-1)\tau})$ is the ordering of indices $\{ 1, 2, \ldots, d \}$ that order the vector $Z_t^{d, \tau}$ in increasing order (see Figure~\ref{fig:illustration}).
The characterization of the statistics of ordinal patterns in a given time series is then a useful tool to characterize the nature of the series.
Since their introduction, ordinal pattern statistics (together with entropy and complexity metrics) have helped scientists in different fields distinguish chaotic and stochastic dynamics, with applications in physics, medicine, and economics, among others.
We refer the reader to \citet{Ribeiro_Jauregui_Zunino_Lenzi_2017} and \citet{Zanin_Olivares_2021} for comprehensive reviews on this topic.

In a recent work, \citet{sapienza2026noise} introduced a hypothesis test to evaluate whether a given time series can be obtained as the noisy version of a reference time series using the theory of majorization.
Furthermore, the same work applies this methodology to assess which of the reduced-order models, those based on low-dimensional chaos or those based on SDEs, better represents the observed record of relative paleointensities (RPIs) obtained from marine sediments.
The conclusion of the work is that the G12 model \citep{Gissinger_2012} provides a better fit than the SDE-based models, including the DB21 model with its originally reported parameter values \citep{Davis_Buffett_2021}.
In this work, we extend this analysis to SDE-based models with longer correlation times $\theta$, and we show that the SDE-based model then also passes the test.

\begin{figure}[t!]
    \centering
    \includegraphics[width=1.0\textwidth]{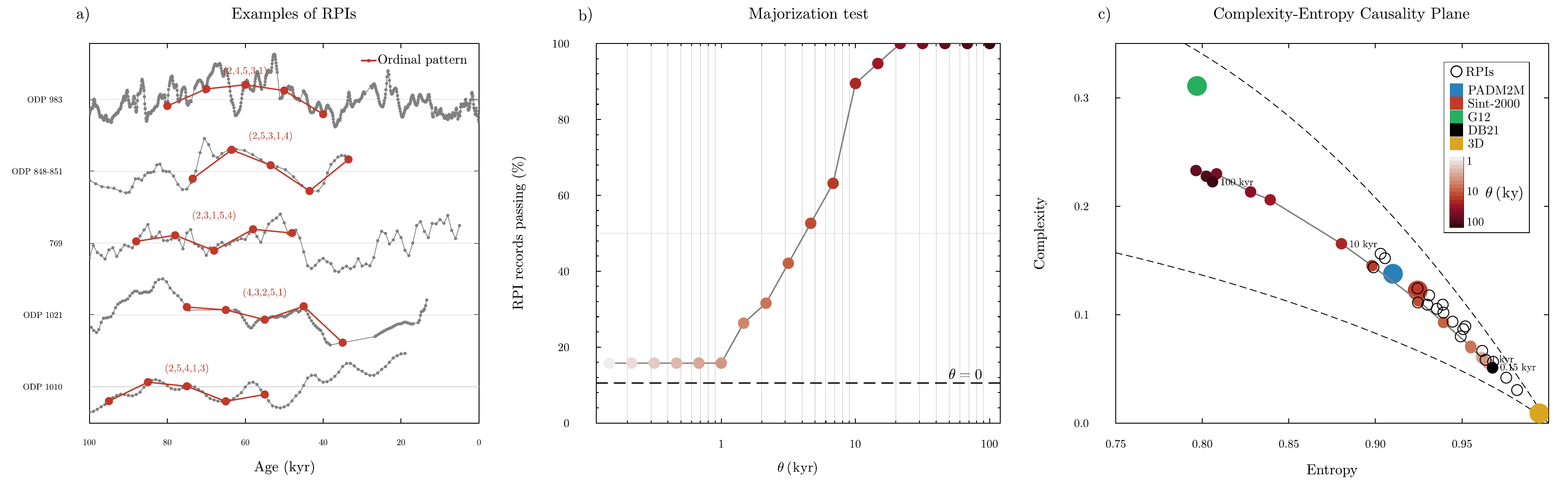}
    \caption{Ordinal pattern and majorization analysis of relative paleointensity (RPI) records. \textbf{a)} Sample of the $22$ RPI records used in this study. \textbf{b)} Percentage of RPI records passing the majorization test as a function of the SDE noise correlation time $\theta$; the null hypothesis is that the RPI is generated as a noise-distorted version of the SDE-based model with correlation time $\theta$. \textbf{c)} Complexity--entropy plane for the SDE-based model across values of $\theta$, showing how longer correlations push the model toward the higher-complexity, lower-entropy region characteristic of chaotic dynamics.}
    \label{fig:ordinal-pattern}
\end{figure}

Figure~\ref{fig:ordinal-pattern}a shows a sample of the $22$ RPI records retained for this study (see \citet{sapienza2026noise} for more details on the selection process).
Each record is linearly interpolated onto a $1\,\mathrm{kyr}$ grid, and ordinal patterns that use points interpolated across a sampling gap longer than the embedding delay ($\tau = 10\,\mathrm{kyr}$) are discarded; records spanning less than $200\,\mathrm{kyr}$ or with fewer than $5\,d! = 600$ remaining patterns are excluded.
The same figure includes an example of an ordinal pattern (red) present in each record.
Figure~\ref{fig:ordinal-pattern}b shows the percentage of RPI records passing the test under the null hypothesis that the RPI is generated as the noise-distorted version of the SDE-based model with correlation time $\theta$.
For short correlation times most RPI records fail the test.
Then, more than half pass for $\theta \gtrsim 4\,\mathrm{kyr}$, and most pass for $\theta \gtrsim 10\,\mathrm{kyr}$.
As noted in the literature on this topic, longer correlations can push a time series towards the region of the complexity-entropy causality plane dominated by chaotic behavior \citep{Rosso_Larrondo_Martin_Plastino_Fuentes_2007}.
This is confirmed in Figure~\ref{fig:ordinal-pattern}c, where longer correlations move the model towards larger complexity and lower entropy regions.
This is consistent with our knowledge of the turbulent equations driving the geodynamo, and with the success of low-dimensional chaotic systems in reproducing reversals.
Longer correlation times $\theta$ generate stochastic trajectories that more closely resemble those produced by chaotic systems, exhibiting statistical features detectable by ordinal pattern statistics that short correlation times, including the white noise case, cannot reproduce.

%% file: sections/discussion.tex
The correlation times of the stochastic forcing we obtain are consistently longer than the ones used in the SDE literature to model the geodynamo.
Many SDE-based models have no memory and use white noise \citep[e.g.,][]{Meduri_Wicht_2016, Buffett_Davis_2018, Morzfeld_Buffett_2019, Buffett_2024, Buffett_Avery_2025}, a choice our three tests reject.
Among the models based on colored noise, the correlation time is between $O(100)\,\mathrm{yr}$ and $O(1)\,\mathrm{kyr}$, usually justified by association with the convective overturn time of the outer core \citep{Buffett_Matsui_2015, Davis_Buffett_2021}.
The AR3 model of \citet{Sadhasivan_Constable_2022} adds a second noise timescale, but this does not push the memory of the forcing beyond $\approx 1\,\mathrm{kyr}$.
The value favored by our three tests, $\theta \approx 10\,\mathrm{kyr}$, is roughly twenty times the $0.5\,\mathrm{kyr}$ used by \citet{Davis_Buffett_2021} for the same double-well potential.
These conclusions are robust to the choice of drift: repeating the calibration and the three tests with the family of symmetric double wells $v(x) = (\gamma/p)\, x \left(1 - |x/x_0|^p\right)$ for $p \in \{ 0.5, 1, 1.5, 2, 3 \}$, which reduces to the drift of \citet{Davis_Buffett_2021} for $p = 1$, and which keeps the equilibria $\pm x_0$ and relaxation rate $\gamma$ fixed while changing the shape of the barrier, leads to the same results.
Interestingly, the scale $\theta \approx 10\,\mathrm{kyr}$ is of the order of the precursor timescales used in early-warning analyses of reversals by \citet{Clement_2004} and \citet{Alberti_Florindo_Michelis_Consolini_2023}.

One reason why none of the SDE-based models captures these long correlations is that these are calibrated against numerical geodynamo simulations with dominant high-frequency signatures, which look more \textit{random} than the paleomagnetic observations we test against.
Figure~\ref{fig:ordinal-pattern}c shows this directly: the dipole component of the reversing numerical 3D simulation described in \citet{Gwirtz_Morzfeld_Fournier_Hulot_2020} and produced by N. Schaeffer (ISTerre, CNRS, Universit\'e Grenoble Alpes), A. Fournier and T. Gastine (both affiliated with Universit\'e de Paris, Institut de Physique du Globe de Paris), sits in the random region of the complexity--entropy plane (orange).
In particular, this explains the much shorter correlation time obtained by \citet{Davis_Buffett_2021}.
The approach recently followed by \citet{Buffett_Avery_Davis_2022} can itself be understood as a way of generating long-range correlations, but the mismatch there is attributed to observational error.
We emphasize that shorter correlation times are still required to reproduce the high-frequency fluctuations of the AD, which our analysis does not capture since sedimentary records average over short fluctuations (see \citet{Roberts_Winklhofer_2004, Ziegler_Constable_Johnson_Tauxe_2011}).
However, these short-range fluctuations do not explain the three long-range features we analyzed in this work.

A natural question is what physical process can sustain correlations over several kiloyears.
We argue that long memory is the price to be paid when reducing a system with many degrees of freedom.
When a high-dimensional system is projected onto a single variable, the eliminated degrees of freedom do not disappear, but reappear as a memory kernel acting on the variable that is retained.
The Mori--Zwanzig formalism makes this precise and provides the tool for constructing non-Markovian reduced-order models, where the influence of the unresolved variables is captured within a memory kernel \citep{zwanzig2001nonequilibrium}.
The same conclusion appears in classical treatments of meta-stable systems, where reducing a Markovian system to low dimension requires the introduction of memory \citep{Hänggi_Talkner_Borkovec_1990}.
Examples of how reduced-order modeling of complex geophysical systems leads to SDE-based modeling with long-term memory have existed in the literature for a long time, for example in climate science \citep{Majda_Timofeyev_Eijnden_2001, demaeyer2017stochastic} and ocean dynamics \citep{kondrashov2015stochastic}.
The mathematical foundations of how fast--slow deterministic systems dominated by small-scale chaos/turbulence lead to probabilistic laws comparable to those used in SDEs have also been established \citep[e.g.,][]{pavliotis2008multiscale, chevyrev2016multiscale}, which is of particular relevance for the modeling of the axial dipole in the scale of kiloyears considering that the underlying equations driving the geodynamo have an e-folding time of $\approx 30\,\mathrm{yr}$ \citep{Hulot_Lhuillier_Aubert_2010}.
Furthermore, it has recently been shown that stochastic components are required in reduced-order or coarse-grained descriptions of deterministic turbulent systems (e.g., multiscale reaction--advection--diffusion systems) \citep{Freitas_Biferale_Desbrun_Eyink_Mailybaev_Um_2026}.

From a data assimilation perspective, reduced-order models of the geodynamo at the kiloyear scale are an attractive alternative to more complex physical data assimilation pipelines, especially those where the underlying physical model is chaotic/turbulent. 
First, as stated above, stochastic modeling is a useful approximation to chaotic/turbulent systems that allows one to include the contribution of degrees of freedom not accounted for by the deterministic reduced-order model \citep{Munch_Rogers_Johnson_Bhat_Tsai_2022}. 
Second, SDE-based models are more attractive than chaotic systems as maximum likelihood methods struggle to recover model parameters when the dynamics are chaotic \citep{Perretti_Sugihara_Munch_2013}.
It is important however to emphasize that there is no unique model that can reproduce observations.
A more reasonable distinction between chaos and noise can be made once we understand that this may depend on the scale at which we are studying the process \citep{Cencini_Falcioni_Olbrich_Kantz_Vulpiani_2000}.
For the purposes of SDE-based models, long correlated noise can reproduce some of the features of chaotic time series, for example the location in the complexity--entropy plane \citep{Rosso_Larrondo_Martin_Plastino_Fuentes_2007} and the power spectrum of the time series at coarse scales \citep{Cencini_Falcioni_Olbrich_Kantz_Vulpiani_2000}.

%% file: sections/conclusions.tex
We have shown that the noise driving SDE-based models of the axial geomagnetic dipole must have a correlation time of at least ${\sim}4\,\mathrm{kyr}$, and most consistently ${\sim}10\,\mathrm{kyr}$.
This is an order of magnitude longer than the values currently in use.
Three independent tests, applied to different paleomagnetic datasets and based on unrelated statistics, agree on this conclusion.
For the asymmetry across reversals, a memoryless double-well diffusion is reversible, and therefore cannot produce a reversal that is asymmetric in time.
The three data-based tests are themselves a contribution of this work.
They are not tied to the SDE family, nor to the particular potential used here.
Any model of the axial dipole, reduced-order or high-dimensional, deterministic or stochastic, generates a time series that should obey the statistics of the paleomagnetic record.
Each test isolates a different signature of long-range correlation.
Together they provide a direct diagnostic of whether a candidate model captures the correlation structure of the geodynamo, no matter how that model is built or how its parameters were calibrated.
Our results further strengthen the point made in previous works about the importance of simple stochastic models to describe the geodynamo \citep{Molina-Cardín_Dinis_Osete_2021, PhysRevResearch.3.013158, Alberti_Florindo_Michelis_Consolini_2023}.

Three directions follow naturally from this work.
The first is the exploration of data assimilation techniques able to construct models that reproduce the statistical properties of the diverse set of paleomagnetic observations, instead of being calibrated against a single one.
The second is an extension of the models themselves.
Here we have focused on the low-frequency range of the dipole variations, which a single correlation time already describes well.
Reproducing the rich spectrum of AD variations will likely require several correlation times used together, each accounting for a different range of the spectrum, in the same spirit as \citet{Sadhasivan_Constable_2022}.
The third is a systematic comparison between the two families of reduced-order models.
Low-dimensional chaotic systems reproduce the statistics of reversals without invoking noise at all, and our ordinal pattern analysis shows that SDE models approach their signature as the correlation time grows.

%% file: sections/acknowledgements.tex
We thank Gabriel Mindlin for useful discussions.
This work has received state funding managed by the French National Research Agency (ANR) under the France 2030 program, reference ANR-23-IACL-0006.

%% file: sections/contribution.tex
FS: conceptualization, data curation, formal analysis, investigation, methodology, software, validation, visualization, writing -- original draft.
FV: formal analysis, investigation, methodology, software.
PG: formal analysis, investigation, methodology, writing -- review and editing.
KG: data curation, investigation, methodology, validation, writing -- review and editing.

%% file: sections/software.tex
The code used for this work can be found in the public repository \url{https://github.com/facusapienza21/Svalinn.jl}.
The version that reproduces all the results and figures of this work (folder \texttt{examples/tests}, with its pinned Julia environment and input datasets) is archived in \citet{facundo_sapienza_2026_25122038}.
The RPI dataset was originally compiled for \citet{Ziegler_Constable_Johnson_Tauxe_2011} and is publicly available at \url{https://earthref.org/ERDA/1139/}.


%% file: appendices/A1.tex
We consider simulations of the SDE given by Equation \eqref{eq:SDE_original} (and Equation \eqref{eq:SDE_white} when $\theta = 0$).
Equation \eqref{eq:SDE_white} is written in Stratonovich form, since this is the interpretation obtained in the colored-noise limit $\theta \rightarrow 0$ of Equation \eqref{eq:SDE_original} \citep{Gardiner2009}.
Since we use additive noise ($g \equiv 1$), this term vanishes and both interpretations coincide, so the choice of integrator does not affect the limiting solution.
For each choice of $\theta$, we calibrate the noise level $\sigma (\theta)$ such that the resulting SDE has the same mean chron length as the reference model of \citet{Davis_Buffett_2021}, while the drift parameter $\gamma$ is kept fixed at their value.
Linearizing the drift around each well, where the relaxation rate is $\gamma$, the stationary variance of $X_t$ is proportional to $\sigma^2\theta / (1 + \gamma\theta)$, and keeping it equal to that of the reference model gives the approximation $\sigma^2(\theta) \approx \sigma_0^2 \, \frac{\theta_0}{\theta} \, \frac{1 + \gamma \theta}{1 + \gamma \theta_0}$, with $\sigma_0$ the noise level of the reference model; the calibrated values closely follow this expression.
Multiple simulations are run for each value of $\theta$ with different initializations and seeds.
The first million years of observations are discarded as burn-in. 
Exact integration of the Ornstein--Uhlenbeck process for any time discretization (Equation \eqref{eq:OU}) is possible \citep{Gillespie_1996}, and direct numerical integration should be avoided as it produces artificial spikes in the limit $\theta \rightarrow 0$.

%% file: appendices/A2.tex
Given a chron interval $[T_i, T_{i+1}]$ of normal polarity followed by the reverse chron $[T_{i+1}, T_{i+2}]$ (the opposite transition is analogous), we define the decline time at threshold $h \geq h_0$ as
\begin{equation}
    T_i^\downarrow (h) = \sup \{ t \in [T_i, T_{i+1}] : h < X_t\}.
\end{equation}
Then, the recovery time of the AD is defined as
\begin{equation}
    T_i^\uparrow (h) = \inf \{ t \in [T_{i+1}, T_{i+2}] : X_t < - h \}.
\end{equation}
Notice that when $h = h_0$ we have $T_i^\uparrow (h_0) = T_{i+1}$. 
In the interval $[T_i^\downarrow, T_i^\uparrow]$ in which the reversal occurs, we define the reversal interval $[T_i^{0-}, T_i^{0+}]$ as
\begin{equation}
    T_i^{0-} = \inf \{ t > T_i^\downarrow : X_t = 0 \}
    \qquad
    T_i^{0+} = \sup \{ t < T_i^\uparrow : X_t = 0 \}.
\end{equation}
We finally define the decline and recovery intervals as $\delta t_i^\downarrow = T_i^{0-} - T_i^\downarrow$ and $\delta t_i^\uparrow = T_i^\uparrow - T_i^{0+}$, respectively.

All crossing times are computed on the sampled trajectories by linear interpolation between consecutive samples, and transitions for which $T_i^\downarrow$ or $T_i^\uparrow$ does not exist are excluded (see Appendix~\ref{appendix:asymmetry-definitions}).
For the two reconstructions, the chron boundaries $T_i$ are obtained with the same hysteresis criterion as for the simulations ($h_0 = x_0/2$), which recovers exactly the five reversals of the last $2\,\mathrm{Ma}$, since the Cobb Mountain subchron never reaches $\pm h_0$.
Since the sign of the reconstructed dipole is assigned from the polarity timescale, the observed records cross zero only once per reversal and $T_i^{0-} = T_i^{0+}$.

The statistic $R_i$ in Equation~\eqref{eq:R_statistic} is only defined when both the decline time $T_i^\downarrow(h)$ and the recovery time $T_i^\uparrow(h)$ exist, that is, when the chron preceding the transition rises above $h$ and the chron following it falls below $-h$ before the next polarity change.
Because chron boundaries are set by the lower threshold $h_0 < h$, a chron can be confirmed by the hysteresis criterion without ever reaching the level $h$; the corresponding sets are then empty and $R_i$ cannot be computed.
Transitions for which either $T_i^\downarrow$ or $T_i^\uparrow$ does not exist are therefore excluded from the analysis.
Each such chron removes two transitions, the one entering it (no $T_i^\uparrow$) and the one leaving it (no $T_i^\downarrow$), so both types of exclusion occur in equal numbers.
With $h = 0.8\,x_0$, the fraction of excluded simulated transitions is about $28\%$ for $\theta = 0$ and decreases steadily with the correlation time, down to about $4\%$ for $\theta \gtrsim 30\,\mathrm{kyr}$.
None of the ten observed transitions (five reversals in each of Sint-2000 and PADM2M) is excluded.
The exclusion rule does not bias the statistic: the map $X_t \mapsto -X_{-t}$ exchanges the preceding and following chrons, and hence the conditions defining $T_i^\downarrow$ and $T_i^\uparrow$, so the set of retained transitions is invariant under time reversal and $\mathbb{E}[R_i] = 0$ still holds exactly for $\theta = 0$ (Appendix~\ref{appendix:symmetric-diffusion}).
We verified this numerically: for $\theta = 0$ the mean of $R_i$ over the retained transitions is consistent with zero within its standard error.
Finally, the first and last transitions of each simulated record are not used, as their preceding (respectively following) chron is truncated by the burn-in (respectively the end of the record).

For the asymmetry test, a single long realization is simulated for each value of $\theta$, sampled every $0.5\,\mathrm{kyr}$ and extended until it contains $5000$ transitions after the burn-in.
The search for $T_i^\downarrow$ and $T_i^\uparrow$ extends over the full adjacent chrons, without any fixed window around the reversal, so that neither the decline nor the recovery interval can be truncated.
The test of means is performed separately for each reconstruction, with $n = 5$ observed values of $R_i$.
For a given $\theta$, the null distribution of the sample mean $\bar R$ is obtained by Monte Carlo: we draw $5$ transitions with replacement from the simulated values of $R$ at that $\theta$, compute their mean, and repeat $2 \times 10^5$ times.
The two-sided $p$-value is $p = \min\{1,\, 2 (\min(N_\ge, N_\le) + 1)/(N + 1)\}$, where $N_\ge$ ($N_\le$) is the number of resampled means larger (smaller) than or equal to the observed $\bar R$, and $N$ the number of resamples.

%% file: appendices/A3.tex
We consider the white-noise model \eqref{eq:SDE_white} with a time-independent drift $v(x)$ and $g>0$, and assume the parity conditions
\begin{equation}\label{eq:parity}
v(-x) = -v(x), \qquad g(-x) = g(x),
\end{equation}
which hold for the double-well drift $v(x)=-\gamma (x/x_0)(|x|-x_0)$ and for $g\equiv 1$. We use the chron boundaries $T_i$, the threshold $h$, the times $T_i^\downarrow$, $T_i^\uparrow$, $T_i^{0\pm}$ and the intervals $\delta t_i^\downarrow$, $\delta t_i^\uparrow$ of Appendix~\ref{appendix:asymmetry-definitions}.
Consider a transition from normal to reverse polarity (the opposite case follows by $x\mapsto -x$).
By construction, $X_{T_i^\downarrow}=h$, $X_{T_i^\uparrow}=-h$, and $|X_t|\le h$ on $[T_i^\downarrow,T_i^\uparrow]$; that is, the path between these two times is a transition from $[h,\infty)$ to $(-\infty,-h]$.
We define the \emph{decline segment} $\Gamma_i^\downarrow$ and the \emph{recovery segment} $\Gamma_i^\uparrow$ by
\begin{equation}
\Gamma_i^\downarrow(s) = X_{T_i^\downarrow+s},\quad 0\le s\le \delta t_i^\downarrow,
\qquad
\Gamma_i^\uparrow(s) = X_{T_i^{0+} + s},\quad 0\le s\le \delta t_i^\uparrow .
\end{equation}
$\Gamma_i^\downarrow$ goes from $h$ to $0$ and $\Gamma_i^\uparrow$ goes from $0$ to $-h$, so its time reversal $\overleftarrow{\Gamma}{}_i^\uparrow(s)=\Gamma_i^\uparrow(\delta t_i^\uparrow-s)$ goes from $-h$ to $0$.

\begin{proposition}\label{prop:symmetry}
Under \eqref{eq:SDE_white} and \eqref{eq:parity}, for every $h\ge h_0$ and every noise level, the random path defined by the decline segment has the same probabilistic distribution as minus the recovery segment, $\Gamma_i^\downarrow \;\overset{d}{=}\; -\overleftarrow{\Gamma}{}_i^\uparrow$.
Moreover, $(\delta t_i^\downarrow,\delta t_i^\uparrow)\overset{d}{=}(\delta t_i^\uparrow,\delta t_i^\downarrow)$, which implies $R_i\overset{d}{=}-R_i$ in \eqref{eq:R_statistic} and $\mathbb{E}[R_i]=0$.
\end{proposition}

\begin{proof}
Let $Y_i(s)=X_{T_i^\downarrow+s}$, $0\le s\le \ell_i:=T_i^\uparrow-T_i^\downarrow$, be the whole transition path, and let $\Psi$ act on paths by $(\Psi y)(s) = -y(\ell-s)$. We use two facts.

\emph{(a) Reversibility.} A scalar diffusion is reversible with respect to its speed measure, with density proportional to $g(x)^{-2}\exp\!\big(\int_0^x 2v/g^2\big)$. 
Equivalently, its stationary probability current vanishes. 
For reversible diffusion processes, the time reversal of a transition path from a set $\mathcal{A}$ to a set $\mathcal{B}$ (from its last exit from $\mathcal{A}$ to its first hit of $\mathcal{B}$) has the law of a transition path from $\mathcal{B}$ to $\mathcal{A}$ (see, e.g., \citealt{Lu_Nolen_2015}; in one dimension this also follows from \citealt{Williams_1974}). 
Applied to $\mathcal{A}=[h,\infty)$, $\mathcal{B}=(-\infty,-h]$, we conclude that the reversal of $Y_i$ has the law of a reverse-to-normal transition path.

\emph{(b) Parity.} By condition \eqref{eq:parity}, $-X$ solves the same equation as $X$, so a reverse-to-normal transition path has the law of $-Y_i$.

Combining (a) and (b), $Y_i\overset{d}{=}\Psi Y_i$. The map $\Psi$ sends the first zero of a path to the last one, so it exchanges decline and recovery: the decline segment of $\Psi Y_i$ is $-\overleftarrow{\Gamma}{}_i^\uparrow$ and its recovery segment is $-\overleftarrow{\Gamma}{}_i^\downarrow$. Hence $(\Gamma_i^\downarrow,\Gamma_i^\uparrow)\overset{d}{=}(-\overleftarrow{\Gamma}{}_i^\uparrow,-\overleftarrow{\Gamma}{}_i^\downarrow)$, which gives both claims.
\end{proof}


By Proposition~\ref{prop:symmetry}, a symmetric double-well diffusion driven by white noise predicts a perfectly time-symmetric intensity dip, at any noise amplitude. 
Such models therefore cannot reproduce the observed phenomenon of asymmetry around a reversal.